\documentclass[aps,prd,twocolumn,superscriptaddress,nofootinbib,floatfix]{revtex4-2}

\usepackage{amsmath,amssymb,amsthm}
\usepackage{bm}
\usepackage{graphicx}
\usepackage[colorlinks=true,linkcolor=blue,citecolor=blue,urlcolor=blue]{hyperref}

\newcommand{\Ab}{\bar{A}}
\newcommand{\Bb}{\bar{B}}
\newcommand{\R}{\mathfrak{R}}
\newcommand{\T}{\mathcal{T}}
\newcommand{\N}{\mathcal{N}}
\newcommand{\nH}{n_{H}}
\newcommand{\nC}{n_{C}}
\newcommand{\Teff}{T_{\rm eff}}
\newcommand{\ket}[1]{|#1\rangle}
\newcommand{\bra}[1]{\langle #1|}
\newcommand{\proj}[1]{|#1\rangle\langle #1|}
\newcommand{\Tr}{\operatorname{Tr}}
\newcommand{\up}{{\uparrow}}
\newcommand{\dn}{{\downarrow}}
\newcommand{\ud}{{\uparrow\downarrow}}

\newtheorem{proposition}{Proposition}

\begin{document}

\title{Exact transfer laws, detailed balance, and phase sensitivity of
quantum-state texture for Dirac fields in Schwarzschild--de Sitter spacetime}

\author{Nitesh K. Dubey}
\email[Contact author: ]{nitesh.dubey@iiap.res.in}
\affiliation{Indian Institute of Astrophysics, Block 2, Koramangala, Bengaluru 560034, India}
\affiliation{Pondicherry University, R.V. Nagar, Kalapet, Puducherry 605014, India}

\date{\today}

\begin{abstract}
Quantum-state texture depends on the relative phases of a density matrix
through a single number, the grand sum of its elements. We ask what this adds to
entanglement for Dirac-field modes shared between the black-hole and
cosmological horizons of Schwarzschild--de Sitter spacetime, within the
single-mode approximation and the thermally opaque membrane construction. In the
one-particle sector each horizon acts on a Kruskal spin as a pair of
complementary quantum erasure channels whose erasure probabilities are
Fermi--Dirac occupation numbers. Because the erasure flags carry no coherence,
the two-body grand sum in every bipartition obeys an exact transfer law for
arbitrary initial states: it equals its initial value times the probability
that both modes received their spins, the same factor that multiplies the
negativity. Its magnitude is therefore conserved horizon by horizon, as the
negativity is, and the ratio of the two cross-horizon grand sums is a Boltzmann
factor at the effective temperature $T_{\rm eff}=T_HT_C/(T_H-T_C)$. We prove
that the grand sum across the black-hole horizon has a single maximum in
frequency, a few cosmological temperatures above zero for a small black hole,
and find that the grand sum across the cosmological horizon, though
non-monotonic in the mass, exceeds its de Sitter value. For a singlet the accessible texture grows linearly in $\omega/T_H$,
and at low temperature a measurement projecting onto the textureless state
gains Fisher information on the Hawking temperature by a factor of order
$e^{\omega/T_H}$ over a state with the same negativity: a relative phase to
which entanglement is blind becomes a resource for detecting the Hawking
effect. Finally, fermion-parity superselection gives every physical two-mode
state a rugosity of at least $\ln(9/5)$, so the physical content of texture
lies in the grand sum.
\end{abstract}

\maketitle

\section{Introduction}
\label{sec:intro}

Relativistic quantum information asks how horizons, acceleration and curvature
degrade, redistribute or create quantum
resources~\cite{Crispino2008,FuentesMann2005,Alsing2006}. The simplest model of
a black hole in an accelerating universe~\cite{Riess1998,Perlmutter1999} is the
Schwarzschild--de Sitter (SdS) geometry, which has a black-hole event horizon
(BEH) and a cosmological event horizon (CEH) at different Hawking
temperatures~\cite{GibbonsHawking1977}. Because the region between them is not in
global equilibrium, field modes near each horizon are usually quantized after a
thermally opaque membrane has been placed between the
horizons~\cite{GomberoffTeitelboim2003,Bhattacharya2018,BhattacharyaJoshi2022}.
The entanglement of field modes, and its redistribution between
accessible and inaccessible modes, has been worked out for scalar and Dirac
fields~\cite{BhattacharyaJoshi2022,BaoWu2025, DubeyKolekar2025, DubeyKolekar2026, MartinMartinezLeon2010, MartinMartinezGarayLeon2010}.

Quantum-state texture (QST)~\cite{Parisio2024} measures how far a density
matrix, written in a fixed basis, lies from the uniform superposition of all
basis states. Its basic monotone, the state rugosity, depends on a single number,
the grand sum of all matrix elements, and is therefore sensitive to phases that
magnitude-based coherence quantifiers ignore~\cite{Baumgratz2014} and that,
when they are local, usual entanglement measure ignores~\cite{VidalWerner2002}.
The framework has been extended in several
directions~\cite{Wang2025,Zhang2025,Muthuganesan2026,Cui2025,Cao2026,Greenwood2026}
and applied to quantum phase transitions~\cite{Patra2026}, to accelerated
detectors~\cite{HuangQIP2025} and to Dirac modes in SdS
spacetime~\cite{HuangPLB2026}.

The phase sensitivity of texture raises three questions in a spacetime with two
horizons. When the Hawking effect redistributes quantum resources between
accessible and inaccessible modes, is texture conserved, as entanglement is? How
is texture related to entanglement and to the thermodynamics of the two
horizons? And does the relative phase of the initial state, to which every
entanglement measure is blind, change what texture reveals about the Hawking
effect? 

Here we answer these questions in closed form, for arbitrary initial states. The
answer rests on one structural observation: in the one-particle sector each
horizon acts on a Kruskal spin through a pair of complementary quantum erasure
channels, and the erasure flags carry no coherence. It follows that what is
conserved, as the negativity is, is the magnitude of the grand sum, not the
rugosity; that the nonlinear constraint is a closed-form function of the two
occupation numbers, fixed by an exact linear transfer law; that the opposite
trends of texture and entanglement come from the minus sign in the definition of
the rugosity, together with the initial phase and, for bipartitions that contain
a partner mode, a phase convention behind the horizons; that the total texture
distinguishes high from low temperature; and that the relative phase can make
texture a more sensitive probe of the Hawking effect than entanglement. Where
these exact results revise earlier numerical conclusions, we note it at the
point where the relevant quantity is derived.

Our results are the following. (i) The Hawking effect at each horizon is a pair
of complementary erasure channels, and the surface gravities and the three
temperatures of SdS spacetime take closed forms that fix their parameter
dependence (Sec.~\ref{sec:setup}). (ii) The two-body grand-sum coherence, which
together with the one-body terms fixes the rugosity (Sec.~\ref{sec:texture}),
obeys an exact transfer law for \emph{arbitrary} initial states, with the same
weights as the negativity (Sec.~\ref{sec:transfer}). This gives conservation
laws for the magnitude of the grand sum, though not for the rugosity, and makes
its relation to entanglement explicit. (iii) The ratio of the two-body grand sums
across the two horizons is a Boltzmann factor at the effective equilibrium
temperature of SdS
spacetime~\cite{Shankaranarayanan2003,Urano2009,Bhattacharya2016,PappasKanti2017,BhattacharyaJoshi2022},
which increases with the black-hole mass at fixed $\Lambda$. (iv) The frequency
and mass dependence of all bipartitions follows analytically
(Sec.~\ref{sec:dependence}). (v) For a singlet initial state the accessible
texture becomes a logarithmic thermometer of the BEH, whose sensitivity depends
on a phase to which every entanglement measure is blind (Sec.~\ref{sec:phase}).
(vi) We separate convention-dependent statements from physical ones, including a
bound imposed by fermion-parity superselection (Sec.~\ref{sec:conventions}).

We use $G=c=\hbar=k_B=1$, and quote numbers in units in which $\Lambda=1$.

\section{Horizons, temperatures and Dirac modes}
\label{sec:setup}

\subsection{Surface gravities in closed form}
\label{sec:horizons}

The SdS metric is $ds^2=-f\,dt^2+f^{-1}dr^2+r^2d\Omega^2$ with
\begin{equation}
f(r)=1-\frac{2M}{r}-\frac{\Lambda r^2}{3}.
\label{eq:metric}
\end{equation}
For $0<m\equiv3M\sqrt\Lambda<1$, $f$ has exactly two positive zeros, the BEH
$r_H$ and the CEH $r_C>r_H$, and is positive between them. Writing
$m=\cos3\theta$ with $0<\theta<\pi/6$, they are $r_{H,C}=2c_{H,C}/\sqrt\Lambda$
with
\begin{equation}
c_H=\cos\!\big(\theta+\tfrac{\pi}{3}\big),\qquad
c_C=\cos\!\big(\theta-\tfrac{\pi}{3}\big),
\label{eq:roots}
\end{equation}
which satisfy $0<c_H<\tfrac12<c_C<\tfrac{\sqrt3}{2}$ and
\begin{equation}
c_H+c_C=\cos\theta,\qquad 4c_Hc_C=2\cos2\theta-1.
\label{eq:sumprod}
\end{equation}
The pure de~Sitter limit $M\to0$ corresponds to $\theta\to\pi/6$, and the Nariai
limit $m\to1$ to $\theta\to0$, where $r_H,r_C\to1/\sqrt\Lambda$.

At either horizon, $f(r_i)=0$ gives $f'(r_i)/2=(1-\Lambda r_i^2)/(2r_i)$, so the
surface gravities $\kappa_H=f'(r_H)/2$ and $\kappa_C=-f'(r_C)/2$ are
\begin{equation}
\frac{\kappa_H}{\sqrt\Lambda}=\frac{1}{4c_H}-c_H,\qquad
\frac{\kappa_C}{\sqrt\Lambda}=c_C-\frac{1}{4c_C},
\label{eq:kappas}
\end{equation}
both positive because $4c_H^2<1<4c_C^2$. With Eq.~\eqref{eq:sumprod} their
difference and product take the closed forms
\begin{equation}
\begin{gathered}
\frac{\kappa_H-\kappa_C}{\sqrt\Lambda}=\frac{4\cos\theta\,\sin^2\theta}{2\cos2\theta-1},\\
\frac{\kappa_H\kappa_C}{\Lambda}=\frac{(4\cos^2\theta-1)\sin^2\theta}{2\cos2\theta-1}.
\end{gathered}
\label{eq:diffprod}
\end{equation}
We write $T_{H,C}=\kappa_{H,C}/2\pi$ for the Hawking
temperatures~\cite{GibbonsHawking1977} and define the effective equilibrium
temperature by
\begin{equation}
\begin{gathered}
\frac{1}{\Teff}\equiv\frac{1}{T_C}-\frac{1}{T_H},\\
\Teff=\frac{T_HT_C}{T_H-T_C}
=\frac{\sqrt\Lambda}{2\pi}\Big(\cos\theta-\frac{1}{4\cos\theta}\Big),
\end{gathered}
\label{eq:Teff}
\end{equation}
where the last form is the ratio of the two expressions in
Eq.~\eqref{eq:diffprod}. This combination of the two horizon temperatures
appears in thermodynamic treatments of SdS
spacetime~\cite{Shankaranarayanan2003,Urano2009,Bhattacharya2016,PappasKanti2017,BhattacharyaJoshi2022};
it involves only the two horizons that bound the static region.

Equations~\eqref{eq:kappas}--\eqref{eq:Teff} make the main properties of the
three temperatures immediate. (a) Since $\cos2\theta>\tfrac12$ for
$\theta<\pi/6$, the difference in Eq.~\eqref{eq:diffprod} is positive, so
$T_H>T_C$, with equality only in the Nariai limit, where $T_H-T_C$ vanishes as
$\theta^2$. (b) At fixed $\Lambda$, increasing $M$ decreases $\theta$, which
increases $c_H$ and $\cos\theta$ and decreases $c_C$. By Eqs.~\eqref{eq:kappas}
and \eqref{eq:Teff}, $T_H$ and $T_C$ both decrease monotonically with $M$, whereas
$\Teff$ \emph{increases}, from the de~Sitter value $\sqrt{\Lambda/3}/2\pi$ to the
finite Nariai value $3\sqrt\Lambda/8\pi$. (c) At fixed $M$, $\kappa_H=3M/r_H^2-1/r_H$
decreases monotonically as $\Lambda$ grows, but $\kappa_C=1/r_C-3M/r_C^2$ is
maximal at $r_C=6M$. The CEH temperature therefore peaks,
\begin{equation}
T_C^{\max}=\frac{1}{24\pi M}\quad\text{at}\quad
\Lambda=\frac{1}{18M^2}=\frac{\Lambda_N}{2}\ \ \big(m=1/\sqrt2\big),
\label{eq:TCmax}
\end{equation}
where $\Lambda_N=1/(9M^2)$ is the Nariai value: the cosmological constant is not a
monotonic temperature knob for the CEH. For a small black hole,
$\kappa_H=(4M)^{-1}[1-\tfrac{16}{3}M^2\Lambda+O(M^4\Lambda^2)]$ and
$\kappa_C=\sqrt{\Lambda/3}\,[1-2M\sqrt{\Lambda/3}+O(M^2\Lambda)]$; near the Nariai
limit, $\kappa_{H,C}\simeq\sqrt{2\Lambda(1-m)/3}\,(1\pm2\theta/\sqrt3)$ with
$\theta\simeq\sqrt{2(1-m)}/3$. All temperatures and frequencies refer to the
Killing field $\partial_t$. A different normalization~\cite{BoussoHawking1996}
rescales $T_H$, $T_C$, $\Teff$ and $\omega$ by a common factor, so every
occupation number below, which depends only on $\omega/T$, is unchanged;
statements about the temperatures themselves, and trends at
fixed $\omega$ refer to the $\partial_t$ normalization.

\subsection{The Hawking effect as an erasure channel}
\label{sec:modes}

A thermally opaque membrane between the horizons splits the static region
$r_H<r<r_C$ into a part $A$ adjacent to the BEH and a part $B$ adjacent to the
CEH, each quantized with its own Kruskal-like
coordinates~\cite{GomberoffTeitelboim2003,Bhattacharya2018,BhattacharyaJoshi2022}.
The partner modes $\Ab$, behind the BEH, and $\Bb$, beyond the CEH, are causally
disconnected from a static observer. In the single-mode
approximation~\cite{FuentesMann2005,Alsing2006}, whose limitations are discussed
in Ref.~\cite{Bruschi2010}, a Kruskal one-particle state of a massless Dirac mode
of frequency $\omega$ and spin $s\in\{\up,\dn\}$ near the BEH
reads~\cite{Alsing2006}
\begin{equation}
\ket{s_{\kappa_H}}=\sqrt{1-\nH}\,\ket{s_A,0_{\Ab}}
+\epsilon_s\sqrt{\nH}\,\ket{\ud_A,s_{\Ab}},
\label{eq:bog}
\end{equation}
with $\epsilon_\up=-1$, $\epsilon_\dn=+1$, and analogously near the CEH with
$A\to B$, $\Ab\to\Bb$, $\nH\to\nC$. The Bogoliubov angle of
Ref.~\cite{Alsing2006}, $\tan r=e^{-\omega/2T_H}$, gives
\begin{equation}
\nH=\sin^2r=\frac{1}{e^{\omega/T_H}+1},\qquad
\nC=\frac{1}{e^{\omega/T_C}+1}.
\label{eq:occupations}
\end{equation}
The Hawking factors are Fermi--Dirac occupation numbers, $0\le n\le\tfrac12$: the
absence of the Hawking effect corresponds to $n\to0$ and infinite temperature to
$n\to\tfrac12$, never to $n\to1$. Correspondingly,
$\cos r=(e^{-\omega/T_H}+1)^{-1/2}$. Since $T_C<T_H$, $\nC<\nH$ at every $\omega>0$. In terms
of $\Omega\equiv\omega/\sqrt\Lambda$ the occupations depend only on $(m,\Omega)$,
and varying $m$ at fixed $\Omega$ means varying $M$ at fixed $\Lambda$ and
$\omega$.

Equation~\eqref{eq:bog} has a simple channel structure. Tracing out the partner,
a spin state $\sigma$ of the Kruskal mode is mapped to
\begin{equation}
\begin{aligned}
\Lambda_A(\sigma)&=(1-\nH)\,\sigma\oplus\nH\Tr\sigma\,\proj{\ud},\\
\Lambda_{\Ab}(\sigma)&=\nH\,Z\sigma Z\oplus(1-\nH)\Tr\sigma\,\proj{0},
\end{aligned}
\label{eq:channels}
\end{equation}
with $Z=\mathrm{diag}(\epsilon_\up,\epsilon_\dn)$. Both maps are quantum erasure
channels~\cite{BennettErasure1997}. The exterior mode receives the spin intact
with probability $1-\nH$ and is otherwise left in the spinless flag state
$\ket{\ud}$; the partner receives it, up to the phase flip $Z$, with probability
$\nH$. The interior channel, with erasure probability $1-\nH\ge\tfrac12$, has zero
quantum capacity, as the no-cloning theorem requires, whereas the exterior channel
has capacity $1-2\nH=\tanh(\omega/2T_H)$~\cite{BennettErasure1997}. Because the
partner states in Eq.~\eqref{eq:bog} are orthogonal, the flags carry no coherence
with the transmitted spin. This single fact controls everything that follows.

We use the local bases $\{\ket\up,\ket\dn,\ket\ud\}$ for $A,B$ and
$\{\ket0,\ket\up,\ket\dn\}$ for $\Ab,\Bb$, which span the states populated by
Eq.~\eqref{eq:bog}; each bipartite system then has dimension $d=9$.
Section~\ref{sec:conventions} shows which results depend on this choice.

\section{Texture and grand-sum coherence}
\label{sec:texture}

For a $d$-dimensional system with reference basis $\{\ket i\}$, the textureless
state is $\ket f=d^{-1/2}\sum_i\ket i$ and the rugosity
is~\cite{Parisio2024}
\begin{equation}
\R(\rho)=-\ln\bra f\rho\ket f=\ln d-\ln\big[1+G(\rho)\big],
\label{eq:rugosity}
\end{equation}
where
\begin{equation}
G(\rho)\equiv\sum_{i\neq j}\rho_{ij}=2\sum_{i<j}\operatorname{Re}\rho_{ij}
\label{eq:G}
\end{equation}
is the \emph{grand-sum coherence}. $G$ is linear in $\rho$, lies in $[-1,d-1]$,
and vanishes for every incoherent state, for which $\R=\ln d$, but also for some
coherent states, such as $(\ket0+i\ket1)/\sqrt2$. It obeys
$|G|\le C_{\ell_1}(\rho)=\sum_{i\ne j}|\rho_{ij}|$~\cite{Baumgratz2014}, with
equality if and only if all off-diagonal elements are real and of one sign.
Despite its name, $G$ is not a coherence measure: the incoherent phase gate
$\mathrm{diag}(1,-i)$ maps $(\ket0+i\ket1)/\sqrt2$, with $G=0$, to $\ket+$, with
$G=1$, so neither $G$ nor $|G|$ is monotone under incoherent
operations~\cite{Baumgratz2014}. The rugosity is faithful, vanishing only for
$\proj f$, and additive, $\R(\rho\otimes\sigma)=\R(\rho)+\R(\sigma)$.
Because $-\ln$ is convex and $\bra f\rho\ket f$ is linear, $\R$ is convex but not
affine: mixing $\proj f$ with an incoherent state in equal proportions gives
$\R=\ln[2d/(d+1)]$, not $\tfrac12\ln d$. The affine quantity is
$\bra f\rho\ket f$; the rugosity itself is not affine under mixing, contrary to
what has been stated~\cite{Parisio2024,HuangPLB2026}. Convexity alone does not
make $\R$ a resource measure; what is needed is that $\R$ cannot increase under
operations that cannot create texture. Since $\proj f$ is the only state with
$\R=0$, such a channel $\Phi$, from dimension $d$ to $d'$, must map $\proj f$ to
the textureless state $\proj{f'}$ of dimension $d'$. Because this output is pure,
each Kraus operator obeys $K_k\ket f=c_k\ket{f'}$, with $\sum_k|c_k|^2=1$. For a
pure state $\ket\psi$, completeness of the Kraus operators gives
$\langle f|\psi\rangle=\sum_kc_k^*\bra{f'}K_k\ket\psi$, and the Cauchy--Schwarz
inequality gives $|\langle f|\psi\rangle|^2\le\bra{f'}\Phi(\proj\psi)\ket{f'}$.
By linearity, $\bra{f'}\Phi(\rho)\ket{f'}\ge\bra f\rho\ket f$ for every $\rho$,
so $\R$ cannot increase under any such channel, and for $d'=d$ the grand sum $G$
cannot decrease. Convexity adds that the texture of a mixture does not exceed
the average texture of its components.

For a bipartite system $XY$ with product basis $\ket{ij}$, $G$ splits into one-
and two-body parts,
\begin{equation}
\begin{gathered}
G(\rho_{XY})=G(\rho_X)+G(\rho_Y)+G^{(2)}_{XY},\\
G^{(2)}_{XY}\equiv\sum_{i\ne k,\;j\ne l}\bra{ij}\rho_{XY}\ket{kl},
\end{gathered}
\label{eq:split}
\end{equation}
because the coherences between basis states that differ in $X$ alone add up to
$G$ of the marginal $\rho_X$. The marginals are removed naturally by the
\emph{correlated texture}
\begin{equation}
\begin{aligned}
\T_{XY}&\equiv\R(\rho_{XY})-\R(\rho_X)-\R(\rho_Y)\\
&=-\ln\frac{1+G(\rho_{XY})}{[1+G(\rho_X)]\,[1+G(\rho_Y)]},
\end{aligned}
\label{eq:corrtexture}
\end{equation}
which vanishes for $\rho_X\otimes\rho_Y$, does not depend on the local dimensions,
and equals $-\ln(1+G^{(2)}_{XY})$ when the marginals are incoherent. It is
defined whenever $\bra f\rho_X\ket f$ and $\bra f\rho_Y\ket f$ are nonzero, and
then lies in $(-\infty,+\infty]$. It is not a correlation monotone. For two
qubits, with $\ket{\Phi^\pm}=(\ket{00}\pm\ket{11})/\sqrt2$ and $I_4$ the
$4\times4$ identity, $\proj{\Phi^+}$ has $\T_{XY}=-\ln2$, whereas
$p\proj{\Phi^-}+(1-p)I_4/4$ with $0<p<1$ has $\T_{XY}=-\ln(1-p)>0$. The local
channel $\rho_X\mapsto\Tr(\rho_X)\proj f$, which cannot create texture, takes
both states to product states with $\T_{XY}=0$, so neither $\T_{XY}$ nor
$-\T_{XY}$ is monotone under such channels.

\section{Transfer law, sum rules and detailed balance}
\label{sec:transfer}

\subsection{Arbitrary initial states}
\label{sec:general}

Consider an arbitrary initial state $\rho_0$ of the two Kruskal spins, one at
each horizon, and let $g_A$, $g_B$ and $g^{(2)}$ be its one- and two-body
grand-sum coherences in the basis $\{\up,\dn\}^{\otimes2}$, and $\N_0$ its
negativity. Each bipartite state of interest is
$\rho_{XY}=(\Lambda_X\otimes\Lambda_Y)(\rho_0)$ with $X\in\{A,\Ab\}$ and
$Y\in\{B,\Bb\}$. Expanding the product of the two erasure
channels~\eqref{eq:channels} gives an orthogonal direct sum of four sectors,
labelled by whether $X$ and $Y$ received their spins. Only the sector in which
both did contains two-body coherence. Its probability is
\begin{equation}
\begin{array}{ll}
W_{AB}=(1-\nH)(1-\nC), & W_{A\Bb}=(1-\nH)\,\nC,\\[2pt]
W_{\Ab B}=\nH(1-\nC), & W_{\Ab\Bb}=\nH\,\nC,
\end{array}
\label{eq:weights}
\end{equation}
and the state in it is $\rho_0$ conjugated by $Z$ on every interior mode. Since
$Z$ reverses the sign of every coherence between $\up$ and $\dn$, we arrive at
the following result.

\begin{proposition}[Transfer law]\label{prop:transfer}
For every initial state $\rho_0$ of the two Kruskal spins, and for all $M$,
$\Lambda$ and $\omega$,
\begin{equation}
G^{(2)}_{XY}=s_{XY}\,W_{XY}\,g^{(2)},\qquad \N_{XY}=W_{XY}\,\N_0,
\label{eq:transfer}
\end{equation}
where $s_{AB}=s_{\Ab\Bb}=+1$ and $s_{A\Bb}=s_{\Ab B}=-1$, i.e.\
$s_{XY}=(-1)^{\#\text{interior modes}}$, and $\N$ is the
negativity~\cite{Peres1996,VidalWerner2002}. The one-body coherences carry
single-horizon weights: $G(\rho_A)=(1-\nH)g_A$, $G(\rho_{\Ab})=-\nH g_A$, and
likewise for $B$ and $\Bb$ with $\nC$ and $g_B$.
\end{proposition}

The statement for $\N$ follows because the partial transpose preserves the
sector decomposition, the three flag sectors remain positive, and conjugation by
$Z$ is a local unitary. We have also checked Eq.~\eqref{eq:transfer} numerically
for random pure and mixed initial states, by constructing the four-mode state
explicitly. Three consequences follow.

\emph{Conservation.} The weights~\eqref{eq:weights} are the joint probabilities of
two independent binary events, so $\sum_{XY}W_{XY}=1$ and
\begin{equation}
\sum_{XY}\big|G^{(2)}_{XY}\big|=\big|g^{(2)}\big|,\qquad
\sum_{XY}\N_{XY}=\N_0,
\label{eq:sumrule}
\end{equation}
for all masses, cosmological constants and frequencies [Fig.~\ref{fig:main}(a)].
The rule also holds horizon by horizon,
$|G^{(2)}_{AB}|+|G^{(2)}_{A\Bb}|=(1-\nH)|g^{(2)}|$ and
$|G^{(2)}_{AB}|+|G^{(2)}_{\Ab B}|=(1-\nC)|g^{(2)}|$, and for the one-body parts,
$|G(\rho_A)|+|G(\rho_{\Ab})|=|g_A|$. The Hawking effect at the two horizons
therefore neither creates nor destroys the magnitudes of the one- and two-body
grand sums carried by the single modes and by the four pairs $XY$; it
redistributes them, exactly as it redistributes the negativity among those
pairs. The signs are not conserved, since
$\sum_{XY}G^{(2)}_{XY}=(1-2\nH)(1-2\nC)\,g^{(2)}$, and these sum rules do not
cover bipartitions such as $A\Ab$, which pair a mode with its own partner. Nor
is the sum of the rugosities conserved, since they are logarithms of $1+G$
(Sec.~\ref{sec:family}).

\emph{Texture and entanglement.} By Eq.~\eqref{eq:transfer}, the two-body grand
sum and the negativity are both proportional to $W_{XY}$ for \emph{every}
initial state, and when $\N_0\ne0$ their ratio,
$G^{(2)}_{XY}/\N_{XY}=s_{XY}\,g^{(2)}/\N_0$, is a constant fixed by the initial
state. The full grand sum $G(\rho_{XY})=G(\rho_X)+G(\rho_Y)+G^{(2)}_{XY}$ can
therefore depend on the spacetime differently from $\N_{XY}$ only through the
one-body terms, each governed by a single horizon; the rugosity $\R_{XY}$ adds
the logarithm of Eq.~\eqref{eq:rugosity}.

\emph{Detailed balance.} Because $n/(1-n)=e^{-\omega/T}$, the weights obey
\begin{equation}
\frac{W_{AB}}{W_{\Ab B}}=e^{\omega/T_H},\quad
\frac{W_{AB}}{W_{A\Bb}}=e^{\omega/T_C},\quad
\frac{W_{\Ab B}}{W_{A\Bb}}=e^{\omega/\Teff},
\label{eq:balance}
\end{equation}
together with $W_{AB}W_{\Ab\Bb}=W_{A\Bb}W_{\Ab B}$. For $g^{(2)}\ne0$, ratios
of two-body grand sums are thus independent of the initial state and read off
the temperatures directly; in particular
$G^{(2)}_{\Ab B}/G^{(2)}_{A\Bb}=e^{\omega/\Teff}$. The effective
equilibrium temperature, introduced through thermodynamic
arguments~\cite{Shankaranarayanan2003,Urano2009,Bhattacharya2016,PappasKanti2017},
here governs the balance between the two cross-horizon channels, although the
membrane construction quantizes each horizon with its own temperature. Near the
Nariai limit both cross-horizon weights vanish, but their ratio tends to the
finite value $e^{8\pi\Omega/3}$, set by $\Teff\to3\sqrt\Lambda/8\pi$.

\subsection{The anti-aligned family}
\label{sec:family}

We now specialize to the initial state used in
Refs.~\cite{BaoWu2025,HuangPLB2026}, keeping the relative phase explicit:
\begin{equation}
\ket\Phi=a\,\ket{\up_{\kappa_H},\dn_{\kappa_C}}
+e^{i\varphi}\sqrt{1-a^2}\,\ket{\dn_{\kappa_H},\up_{\kappa_C}},
\label{eq:initial}
\end{equation}
with $0\le a\le1$. Its marginals are incoherent, $g_A=g_B=0$, and
$g^{(2)}=\chi\equiv2a\sqrt{1-a^2}\cos\varphi\in[-1,1]$, $\N_0=a\sqrt{1-a^2}$.
Each reduced state consists of a single $2\times2$ coherent block plus
populations (Appendix~\ref{app:states}), and Eq.~\eqref{eq:transfer} gives
\begin{equation}
G_{XY}=s_{XY}\,\chi\,W_{XY}=2s_{XY}\cos\varphi\,\N_{XY}.
\label{eq:GXY}
\end{equation}
With $d=9$ the four rugosities are
\begin{equation}
\begin{aligned}
\R_{AB}&=\ln9-\ln\!\big[1+\chi(1-\nH)(1-\nC)\big],\\
\R_{A\Bb}&=\ln9-\ln\!\big[1-\chi(1-\nH)\nC\big],\\
\R_{\Ab B}&=\ln9-\ln\!\big[1-\chi\,\nH(1-\nC)\big],\\
\R_{\Ab\Bb}&=\ln9-\ln\!\big[1+\chi\,\nH\nC\big].
\end{aligned}
\label{eq:R4}
\end{equation}
Embedded in
the nine-dimensional basis, the initial state has $\R_0=\ln9-\ln(1+\chi)$,
which diverges for $a=1/\sqrt2$, $\varphi=\pi$, the analogue of the Bell-state
example of Ref.~\cite{Parisio2024}.

Equation~\eqref{eq:GXY} settles the relation between texture and entanglement
for this family: each rugosity is a fixed function of the corresponding
negativity,
\begin{equation}
\R_{XY}=\ln9-\ln\!\big(1+2s_{XY}\cos\varphi\,\N_{XY}\big).
\label{eq:RN}
\end{equation}
For $\varphi=\pi/2$ every bipartition has $\R_{XY}=\ln9$, the incoherent value,
although $\N_{XY}\ne0$ for $0<a<1$: the grand sum, and with it the rugosity, is
blind to the imaginary parts of coherences. For $\cos\varphi>0$, $\R_{AB}$ and
$\R_{\Ab\Bb}$ decrease when the corresponding negativity grows, whereas
$\R_{A\Bb}$ and $\R_{\Ab B}$ increase; for $\cos\varphi<0$ all four directions
are reversed. Opposite trends of texture and entanglement are therefore fixed by
the sign $s_{XY}\cos\varphi$; they do not signal an independent physical
mechanism. For the real phase $\varphi=0$ used in those numerical calculations,
$|G_{XY}|=2\N_{XY}$ exactly, and the ``diametrically opposed'' responses of
texture and entanglement found there follow from Eq.~\eqref{eq:RN} alone. In
$AB$ and $\Ab\Bb$ they are the minus sign in $\R=\ln9-\ln(1+G)$: a rise of $\R$
toward $\ln9$ records the loss of the same coherence that carries the
entanglement, not the growth of an independent resource. In $A\Bb$ and
$\Ab B$, $\R$ and $\N$ rise and fall together.

The total rugosity follows from Eq.~\eqref{eq:GXY} in closed form,
$\sum_{XY}\R_{XY}=4\ln9-\ln\prod_{XY}(1+s_{XY}\chi W_{XY})$. For $\chi>0$ and
$(\nH,\nC)=(0,0)$, $(\tfrac12,0)$ and $(\tfrac12,\tfrac12)$, it equals
\begin{equation}
\sum_{XY}\R_{XY}=4\ln9-
\begin{cases}
\ln(1+\chi),\\
\ln(1-\chi^2/4),\\
2\ln(1-\chi^2/16),
\end{cases}
\label{eq:Rtot}
\end{equation}
respectively, i.e., $8.0958$, $9.0766$ and $8.9180$ for $\chi=1$. The total
rugosity is therefore not conserved, and it is not a function of the conserved
quantity $\sum_{XY}|G_{XY}|=|\chi|$ alone. The nonlinear, temperature-dependent
constraint for this sum is this closed
form: it carries no information beyond Eq.~\eqref{eq:GXY} and is not itself a
conservation law. What is conserved is the magnitude of the grand sum, in the
same sense as the negativity; the rugosity, a logarithm of $1+G$, is not, just
as a sum of logarithmic negativities is not. The middle value in
Eq.~\eqref{eq:Rtot}, approached when only the BEH is hot, is the supremum over
the physical range $0<\nC<\nH<\tfrac12$ (we verified this numerically for
$0<\chi\le1$); it is approached for a small black hole when
$T_C\ll\omega\ll T_H$. The low- and high-temperature limits, the first and last
values in Eq.~\eqref{eq:Rtot}, differ. They would coincide only if both
occupations were sent to unity, as in the high-temperature analysis of the same
numerical study; since $n\to1$ lies outside the fermionic range, neither that
coincidence nor the extremum of the total texture inferred from it survives.
\section{Dependence on frequency and mass}
\label{sec:dependence}

Each rugosity in Eq.~\eqref{eq:R4} is a monotonic function of its weight, so its
parameter dependence is that of $W_{XY}$. We state the results for the weights.
For $\chi>0$, $\R_{AB}$ and $\R_{\Ab\Bb}$ decrease as their weights grow while
$\R_{A\Bb}$ and $\R_{\Ab B}$ increase; for $\chi<0$ the opposite holds. From
Eq.~\eqref{eq:occupations}, $\partial_\omega\ln n=-(1-n)/T$ and
$\partial_\omega\ln(1-n)=n/T$.

\begin{proposition}[Frequency]\label{prop:freq}
At fixed $M$ and $\Lambda$, $W_{AB}$ increases and $W_{A\Bb}$, $W_{\Ab\Bb}$
decrease monotonically with $\omega$, whereas $W_{\Ab B}$ has exactly one maximum,
at the frequency $\omega_\ast$ defined by
\begin{equation}
T_H\big(1+e^{-\omega_\ast/T_H}\big)=T_C\big(1+e^{\omega_\ast/T_C}\big).
\label{eq:omegastar}
\end{equation}
\end{proposition}

\begin{proof}
The statements for $W_{AB}$ and $W_{\Ab\Bb}$ are immediate. For $W_{A\Bb}$,
$\partial_\omega\ln W_{A\Bb}=\nH/T_H-(1-\nC)/T_C<0$, because
$\nH\le\tfrac12\le1-\nC$ and $T_C<T_H$. For $W_{\Ab B}$, the function
$g(\omega)\equiv\partial_\omega\ln W_{\Ab B}=\nC/T_C-(1-\nH)/T_H$ decreases strictly
from $g(0)=1/(2\Teff)>0$ to $g(\infty)=-1/T_H$, so it has a single zero, which is
Eq.~\eqref{eq:omegastar}.
\end{proof}

Equation~\eqref{eq:omegastar} has no closed-form solution, but one iteration for
$T_H\gg T_C$ gives
\begin{equation}
\omega_\ast\simeq T_C\Big(1-\frac{T_C}{2T_H}\Big)
\ln\!\Big(\frac{2T_H}{T_C}-1\Big),
\label{eq:omegastar-asym}
\end{equation}
with a relative error of order $(T_C/T_H)^2\ln(T_H/T_C)$. Near the Nariai limit,
Eq.~\eqref{eq:omegastar-asym} reduces to $\omega_\ast\simeq T_H-T_C$, the leading
term of the exact expansion
$\omega_\ast=(T_H-T_C)[1-5(T_H-T_C)^2/(12T_HT_C)+\dots]$. Being exact at both
ends, Eq.~\eqref{eq:omegastar-asym} stays within $2\%$ of the root of
Eq.~\eqref{eq:omegastar} over the whole range $0<m<1$. For a small black hole the
maximum therefore lies a few $T_C$ above zero and far below $T_H$: at $m=0.01$,
where $T_H/T_C\simeq130$, $\omega_\ast/T_C\simeq5.5$ and
$\omega_\ast/T_H\simeq0.04$. It moves to zero in the Nariai limit.

The peak value of $W_{\Ab B}$ is also bounded analytically. Since $g(0)>0$, it
exceeds the zero-frequency value $\tfrac14$, and it stays below
$\nH\le\tfrac12$. It approaches $\tfrac12$ for a small black hole, where
$\nH\to\tfrac12$ and $\omega_\ast/T_C\to\infty$, and $\tfrac14$ in the Nariai
limit, where $\omega_\ast/T_{H,C}\to0$. For $\chi=1$ the largest rugosity across
the BEH therefore lies between $\ln12$ and $\ln18$. The only non-monotonic
frequency dependence is thus that across the BEH [Fig.~\ref{fig:main}(a)]. The
same single maximum appears in the trends tabulated in Ref.~\cite{HuangPLB2026},
although the conclusions drawn there attribute the non-monotonic behavior to the
CEH and place it where $\omega$ is comparable to both temperatures. By
Eq.~\eqref{eq:omegastar}, that is the case only when $T_H/T_C$ is of order a
few: for a small black hole the maximum lies a few $T_C$ above zero, far below
$T_H$ [Eq.~\eqref{eq:omegastar-asym}], and near the Nariai limit
$\omega_\ast\simeq T_H-T_C$ lies below both temperatures.

\begin{proposition}[Mass]\label{prop:mass}
At fixed $\Lambda$ and $\omega$, $W_{AB}$ increases and $W_{\Ab B}$, $W_{\Ab\Bb}$
decrease monotonically as $M$ grows. $W_{A\Bb}$ is not monotonic: it increases
from its de~Sitter value, reaches a maximum and vanishes in the Nariai limit.
\end{proposition}

\begin{proof}
Let $\beta_{H,C}=\omega/T_{H,C}$; both increase with $M$
(Sec.~\ref{sec:horizons}), so $\nH$ and $\nC$ decrease, which settles $W_{AB}$
and $W_{\Ab\Bb}$. With primes denoting $\partial_m$ at fixed $\Omega$,
$(\ln W_{\Ab B})'=-(1-\nH)\beta_H'+\nC\beta_C'\le-\tfrac12(\beta_H-\beta_C)'
=\tfrac12(\omega/\Teff)'<0$, since $\Teff$ grows with $M$. For $W_{A\Bb}$,
$(\ln W_{A\Bb})'=\nH\beta_H'-(1-\nC)\beta_C'$. As $m\to0$, $\nH\to\tfrac12$,
$\beta_H'\to8\pi\Omega/3$ and $\beta_C'\to4\pi\Omega/3$, so
\begin{equation}
(\ln W_{A\Bb})'\big|_{m\to0}=\frac{4\pi\Omega}{3}\,\nC^{\rm dS}>0,\qquad
\nC^{\rm dS}=\frac{1}{e^{2\sqrt3\pi\Omega}+1},
\label{eq:slope}
\end{equation}
while $W_{A\Bb}\to0$ as $m\to1$.
\end{proof}

Read in terms of rugosities, the monotonic trends must be interpreted with the
sign of Eq.~\eqref{eq:R4} in mind. For $\chi>0$, $\R_{\Ab\Bb}$ grows with $M$
because $W_{\Ab\Bb}$ decreases: the modes inside both horizons receive less
two-body coherence, and the growth does not signal the enhanced correlations
between them.

The non-monotonicity in Proposition~\ref{prop:mass} comes from competition between
the horizons. Two-body coherence across the CEH is fed by the cosmological
Hawking effect (factor $\nC$) and drained by the black-hole one (factor
$1-\nH$). For a small, hot black hole $\nH\simeq\tfrac12$, and increasing $M$
raises $\beta_H$ twice as fast as $\beta_C$ ($\beta_H'\to8\pi\Omega/3$,
$\beta_C'\to4\pi\Omega/3$). The drain therefore weakens slightly faster than the
source fades; by Eq.~\eqref{eq:slope} the net slope is only
$(4\pi\Omega/3)\,\nC^{\rm dS}$, and $W_{A\Bb}$ first grows.

How large this growth can be follows from the detailed-balance
relations~\eqref{eq:balance}. Writing $\nC$ in terms of $\beta_C=\beta_H+\omega/\Teff$,
\begin{equation}
W_{A\Bb}=\frac{1}{(1+e^{-\beta_H})(1+e^{\beta_H+\omega/\Teff})}
\le\frac{1}{2}\,\frac{1}{1+e^{\omega/\Teff}},
\label{eq:Wbound}
\end{equation}
because the denominator increases with $\beta_H\ge0$. Since
$\Teff\le3\sqrt\Lambda/8\pi$, the gain over the de~Sitter value
$W_{A\Bb}^{\rm dS}\equiv W_{A\Bb}(m\to0)=\nC^{\rm dS}/2$ is bounded at every mass,
\begin{equation}
\frac{W_{A\Bb}}{W_{A\Bb}^{\rm dS}}\le
\frac{1+e^{2\sqrt3\pi\Omega}}{1+e^{8\pi\Omega/3}}
\simeq1+\Big(\sqrt3-\frac43\Big)\pi\Omega\qquad(\Omega\ll1).
\label{eq:gainbound}
\end{equation}
Two asymptotic regimes complete the picture. For $\Omega\ll1$ all occupations are
close to $\tfrac12$; expanding $W_{A\Bb}$ to second order in $\beta_{H,C}$ moves
the maximum to the Nariai end, $1-m_\ast\simeq(243\pi\Omega/40)^{1/2}$, accurate
for $\Omega\lesssim10^{-3}$, where the gain saturates the
bound~\eqref{eq:gainbound} to leading order and grows linearly with $\Omega$.
For $\Omega\gtrsim0.2$ the maximum sits near the de~Sitter end. Expanding
$\ln W_{A\Bb}$ to second order in $m$, with
$\sqrt\Lambda/\kappa_H=4m/3+O(m^3)$ and
$\sqrt\Lambda/\kappa_C=\sqrt3+2m/3+5\sqrt3\,m^2/18+O(m^3)$, gives
\begin{equation}
\begin{gathered}
m_\ast\simeq\frac{6\,\nC^{\rm dS}}{D},\qquad
\frac{W_{A\Bb}(m_\ast)}{W_{A\Bb}^{\rm dS}}-1\simeq
\frac{4\pi\Omega\,(\nC^{\rm dS})^2}{D},\\
D\equiv8\pi\Omega\big[1+\nC^{\rm dS}(1-\nC^{\rm dS})\big]
+5\sqrt3\,(1-\nC^{\rm dS}),
\end{gathered}
\label{eq:mstar}
\end{equation}
which is exponentially small in $\Omega$. The gain therefore vanishes at both ends
of the spectrum. A full numerical solution confirms a single maximum at every
frequency, with the largest gain, about $1.2\%$, near $\Omega\approx0.04$, where
the two regimes meet. At $\Omega=1$, Eq.~\eqref{eq:mstar} gives
$m_\ast\approx3\times10^{-6}$ and a relative gain of about $10^{-10}$.

\emph{Limits.} (a) The Schwarzschild limit is $\Lambda\to0$ at fixed $M$ and
$\omega$. Then $T_C\simeq\sqrt{\Lambda/3}/2\pi$, $\nC\to0$ exponentially and
$\nH\to(e^{8\pi M\omega}+1)^{-1}$, so $\R_{A\Bb},\R_{\Ab\Bb}\to\ln9$ while
$\R_{AB}$ and $\R_{\Ab B}$ reduce to their Schwarzschild forms; the leading
corrections, of order $M^2\Lambda$, come from $\kappa_H$. This limit sends
$\Omega\to\infty$ and $m\to0$ \emph{together}. (b) At fixed $\Omega$, $m\to0$ is
instead the small-black-hole limit, $M\to0$ at fixed $\Lambda$ and $\omega$, in
which $\nH\to\tfrac12$, $G_{AB}=-G_{\Ab B}=\tfrac12\chi(1-\nC^{\rm dS})$ and
$G_{\Ab\Bb}=-G_{A\Bb}=\tfrac12\chi\,\nC^{\rm dS}$. The Schwarzschild limit also
has $m\to0$, but it keeps $T_H$ finite and sends $\Omega\to\infty$, whereas here
$T_H\to\infty$ at fixed $\Omega$; the two limits are therefore distinct.
(c) In the Nariai limit both temperatures vanish in the $\partial_t$
normalization and $G_{AB}\to\chi$. (d) For $\omega\ll T_C$ all weights approach
$\tfrac14$, so that $\R_{AB}=\R_{\Ab\Bb}=\ln9-\ln(1+\chi/4)$ and
$\R_{A\Bb}=\R_{\Ab B}=\ln9-\ln(1-\chi/4)$, i.e., $1.9741$ and $2.4849$ for
$\chi=1$.

\emph{The case $\Omega=1$.} The closed forms also fix the complete mass
dependence at $\Omega=1$. Since $\nC$ decreases with $M$,
$\nC\le\nC^{\rm dS}=(e^{2\sqrt3\pi}+1)^{-1}\simeq1.9\times10^{-5}$ for all $m$, so
the two textures across the CEH stay within $\nC^{\rm dS}/2\simeq10^{-5}$ of
$\ln9$, and all visible structure comes from the BEH. For $\chi=1$, $\R_{AB}$
decreases monotonically from $\ln6$ in the small-black-hole limit
($\nH\to\tfrac12$) to $\ln(9/2)$ in the Nariai limit, $\R_{\Ab B}$ from $\ln18$ to
$\ln9$, and the total rugosity from $4\ln9-\ln(3/4)$ to $4\ln9-\ln2$
[cf.\ Eq.~\eqref{eq:Rtot}]. The change takes place on the scale
$m\sim3/(8\pi\Omega)\approx0.1$, where $\beta_H\simeq8\pi\Omega m/3$ becomes of
order one. The Schwarzschild limits and the trends tabulated in that work agree
with Propositions~\ref{prop:freq} and \ref{prop:mass}. The one feature they do
not show, the non-monotonic mass dependence across the CEH, cannot be resolved
at this frequency: its maximum lies at $m_\ast\approx3\times10^{-6}$, with a
relative gain of $10^{-10}$.

\section{The relative phase as a probe}
\label{sec:phase}

\begin{figure}[t]
\includegraphics[width=\columnwidth]{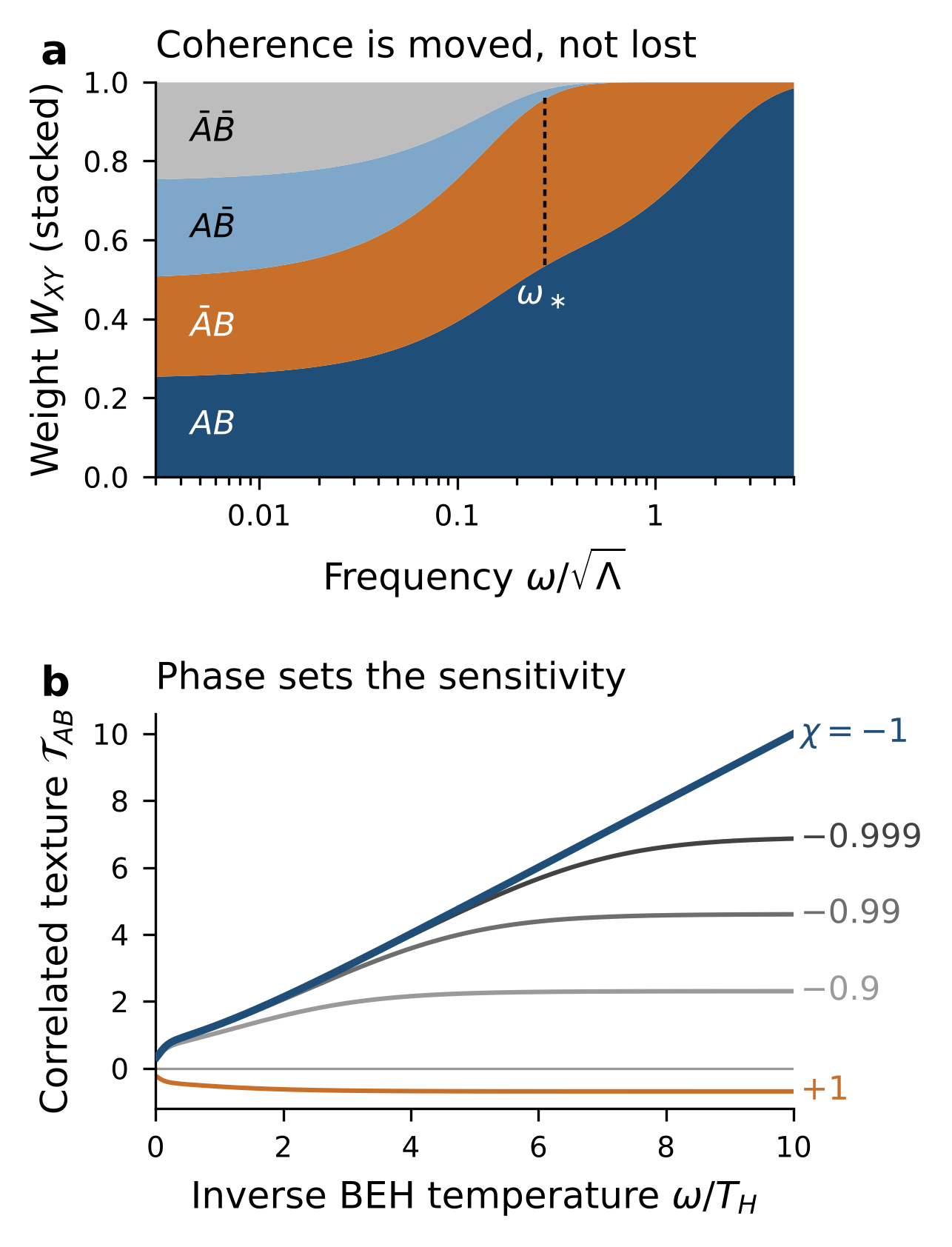}
\caption{(a) Weights $W_{XY}$ of the four bipartitions, stacked, versus frequency
for $m=3M\sqrt\Lambda=0.1$ ($T_H/T_C=13.4$). They fix both the two-body grand-sum
coherence, $G^{(2)}_{XY}=s_{XY}W_{XY}g^{(2)}$, and the negativity,
$\N_{XY}=W_{XY}\N_0$, for any initial state, and they sum to one at every
frequency [Eq.~\eqref{eq:sumrule}]. The dotted line marks the maximum of
$W_{\Ab B}$ at $\omega_\ast$ [Eq.~\eqref{eq:omegastar}]. (b) Correlated texture
$\T_{AB}=-\ln(1+\chi W_{AB})$ of the accessible pair for $m=0.1$ versus
$\omega/T_H$, for several values of $\chi=2a\sqrt{1-a^2}\cos\varphi$. For the
singlet state, $\chi=-1$, the texture grows with unit slope
[Eq.~\eqref{eq:thermometer}]; for $-1<\chi<0$ it saturates at $-\ln(1+\chi)$, and
for $\chi=+1$ at $-\ln2$. The states with $\chi=\pm1$ have the same negativity.}
\label{fig:main}
\end{figure}

For the states~\eqref{eq:initial}, texture carries no information on the spacetime
beyond the weights $W_{XY}$, which also fix the negativity. What it carries in
addition is the relative phase, and the phase in turn controls how texture
responds to the Hawking effect. For $\chi<0$ we write
\begin{equation}
\begin{aligned}
1+G_{AB}&=(1+\chi)+|\chi|\,P_{\rm er},\\
P_{\rm er}&\equiv1-W_{AB}=\nH+\nC-\nH\nC,
\end{aligned}
\label{eq:Per}
\end{equation}
where $P_{\rm er}$ is the probability that at least one horizon has erased its
spin. In the singlet case $\chi=-1$ ($a=1/\sqrt2$, $\varphi=\pi$) the
constant term vanishes and the accessible texture measures the erasure
probability directly,
\begin{equation}
\T_{AB}=-\ln P_{\rm er}\simeq\frac{\omega}{T_H}
-\ln\!\big(1+e^{-\omega/\Teff}\big)\qquad(\omega\gg T_H).
\label{eq:thermometer}
\end{equation}
This is a logarithmic thermometer of the BEH with unit slope in $\omega/T_H$
[Fig.~\ref{fig:main}(b)]. For $-1<\chi<0$ the linear growth stops at
$\T_{AB}\approx-\ln(1+\chi)$, once $P_{\rm er}$ falls below $1+\chi$, and for
$\chi>0$ the texture saturates exponentially fast at $-\ln(1+\chi)$. The negativity
$\N_{AB}=a\sqrt{1-a^2}\,W_{AB}$ is blind to $\varphi$, and at fixed $m$ its
logarithmic sensitivity,
$\partial\ln\N_{AB}/\partial(\omega/T_H)=\nH+(T_H/T_C)\,\nC$, vanishes at low
temperature.

The contrast is also operational. The rugosity is minus the logarithm of the
probability $p=(1+G_{AB})/9$ of the outcome $\ket f$ in the two-outcome measurement
$\{\proj f,\,1-\proj f\}$ on $AB$ (or its parity-projected form, see
Sec.~\ref{sec:conventions}, which has the same statistics). For $\chi=-1$ this
outcome is a dark port that lights up only when a horizon erases a spin. At
fixed $m$, the Fisher information on $\omega/T_H$ per shot is then $\simeq\nH/9$
at low temperature, compared with $\simeq\nH^2/14$ for $\chi=+1$. Their ratio,
$\simeq14/(9\nH)\simeq\tfrac{14}{9}e^{\omega/T_H}$, grows exponentially as the
temperature falls and is already about $85$ at $\omega/T_H=4$; in a local
dimension $d$ it is $2(d-2)/(d\,\nH)$, so its exponential growth does not depend
on $d$. In this sense the relative phase, which no entanglement measure detects,
is a resource for detecting the Hawking effect through texture.

\section{What is physical: conventions, dimension and superselection}
\label{sec:conventions}

Texture is defined relative to a basis, including the phases of its vectors.
Three choices made above therefore deserve comment.

\emph{Phase convention behind the horizons.} The relative sign
$\epsilon_\up=-\epsilon_\dn$ in Eq.~\eqref{eq:bog} reflects a phase convention for
the antiparticle spin states of the partner modes. Redefining
$\ket\up\to-\ket\up$ for both $\Ab$ and $\Bb$ sets $Z=1$, makes all $s_{XY}=+1$,
and turns the signed sum into an exact identity,
$\sum_{XY}G^{(2)}_{XY}=g^{(2)}$; in the convention of Eq.~\eqref{eq:bog} the same
sum equals $g^{(2)}(1-2\nH)(1-2\nC)$. Redefining the phase for one partner only
flips the signs of the two bipartitions that contain it. Hence $|G_{XY}|$, $W_{XY}$,
$\N_{XY}$, the conservation laws~\eqref{eq:sumrule}, the detailed-balance
relations~\eqref{eq:balance}, the accessible texture $\R_{AB}$ and
Propositions~\ref{prop:freq} and \ref{prop:mass} are convention independent,
whereas whether a cross-horizon rugosity lies above or below $\ln9$ depends on how
the inaccessible basis is phased. A statement about the sign of texture across a
horizon is physical only together with the convention. The large rugosities
$\R_{A\Bb}>\ln9$ found across the CEH for $\chi>0$, for
example, reflect the sign $s_{A\Bb}=-1$ and become $\R_{A\Bb}<\ln9$ in the other
convention. By contrast, the reduced states are free of the operator-ordering
ambiguity of fermionic partial traces~\cite{Montero2011}: every coherence in them
connects basis states of equal fermion parity in each mode, so the reordering
signs cancel between bra and ket.

\emph{Local dimension.} The Fock space of a spin-$\tfrac12$ fermionic mode is
four-dimensional, $\{\ket0,\ket\up,\ket\dn,\ket\ud\}$. Here exterior modes never
occupy $\ket0$ and partners never occupy $\ket\ud$, which is why $d=9$ suffices.
Embedding each mode in its full Fock space leaves every $G$ unchanged and shifts
every rugosity by $\ln(16/9)\simeq0.575$. The value $\ln9$, approached by several
textures in the limits of Sec.~\ref{sec:dependence}, is therefore not physical by
itself: for incoherent marginals, such as those of the states~\eqref{eq:initial},
it is the baseline $\R_X+\R_Y$ of Eq.~\eqref{eq:corrtexture}, at which
$\T_{XY}=0$.

\emph{Fermion-parity superselection.} The reference state $\ket f$ superposes
states of different fermion parity, such as $\ket\up$ and $\ket\ud$, and is not a
physical state of the field~\cite{WickWightmanWigner1952,Friis2013}. Physical
states are block diagonal in the total fermion parity of the pair, so that
$\bra f\rho\ket f=\Tr(\rho\,\Pi_f)$ with $\Pi_f=\sum_pP_p\proj fP_p$, where $P_p$
projects onto total parity $p$; $\Pi_f$ is a legitimate measurement operator. The
texture of physical states is therefore well defined and measurable, and
Sec.~\ref{sec:phase} holds with $\Pi_f$ in place of $\proj f$. The textureless
reference, however, is out of reach. The nine product basis states of each pair
split into five of even and four of odd total parity, so
$\bra f\rho\ket f\le5/9$ and $\R\ge\ln(9/5)\simeq0.588$ for every physical
two-mode state: no physical state is textureless. This is one more reason to
regard $G$ or $\T$, rather than the absolute value of $\R$, as the physical
content of texture for fermionic fields.

\section{Conclusions}
\label{sec:conclusions}

For Dirac modes shared between the two horizons of SdS spacetime, texture is
governed by a few exact statements. Each horizon splits a Kruskal spin between
its exterior mode and its partner through two complementary erasure channels,
with erasure probabilities $n$ and $1-n$, where $n$ is a Fermi--Dirac
occupation; the exterior channel has quantum capacity $\tanh(\omega/2T)$ and the
partner channel none. Because the erasure flags carry no coherence, the two-body
grand sum and the negativity of every bipartition $XY$, for any initial state,
equal their initial values multiplied by the same weight $W_{XY}$, the
probability that both modes received their spins; the grand sum also carries a
sign set by a phase convention behind the horizons. The weights are joint
probabilities of two independent events, so the Hawking effect redistributes
both quantities without loss: the magnitudes of the two-body grand sums add up
to that of the initial state, as the negativities add up to the initial
negativity, and both rules hold horizon by horizon; the one-body grand sums obey
the same rule mode by mode. In the convention in which every partner sign is
positive, the signed two-body grand sum is itself conserved. Ratios of the
weights are Boltzmann factors at $T_H$, $T_C$ and $\Teff$, so the effective
equilibrium temperature, which at fixed $\Lambda$ grows with the black-hole mass
while both horizon temperatures fall, sets the balance between the two
cross-horizon channels.

These laws fix the parameter dependence analytically. The grand sum across the
BEH peaks at a single frequency, Eq.~\eqref{eq:omegastar}, a few $T_C$ above
zero for a small black hole and near $T_H-T_C$ close to the Nariai limit. The
grand sum across the CEH first rises with the mass, by at most about $1.2\%$
above its de~Sitter value, and then vanishes in the Nariai limit. For the
anti-aligned states each rugosity is a fixed function of its own negativity and
of the initial phase, $\R_{XY}=\ln9-\ln(1+2s_{XY}\cos\varphi\,\N_{XY})$; for
$\varphi=\pi/2$ every rugosity keeps its incoherent value although the modes
are entangled. What texture adds to entanglement is thus the relative phase,
and the phase is useful: for the singlet the accessible texture is a
logarithmic thermometer of the BEH with unit slope in $\omega/T_H$, and at low
temperature a measurement of the textureless outcome gains Fisher information
on the Hawking temperature by a factor of order $1/\nH$ over the state with
$\chi=+1$, which has the same negativity.

The weights, the negativities, the magnitudes of the grand sums and the
accessible texture are convention independent; the sign of cross-horizon
texture and the baseline $\ln9$ are not. The reduced states are free of the
ordering ambiguity of fermionic partial traces. Under fermion-parity
superselection, however, no physical state is textureless: every physical
two-mode state has $\R\ge\ln(9/5)$, so $G$ and $\T$ carry the physical content
of texture. More generally, the rugosity cannot increase under any channel that
maps textureless states to textureless states, but it is convex rather than
affine, and neither $G$ nor $\T$ is a resource monotone.

The erasure structure is specific to the one-particle sector in the single-mode
approximation. Initial states with Kruskal-vacuum components, for which the
Bogoliubov transformation is a two-mode squeezer, treatments beyond the
single-mode approximation~\cite{Bruschi2010}, and detector-based protocols will
show which of these relations survive. The detailed-balance relations, by
contrast, require only that each horizon independently populates its modes with
a Fermi--Dirac distribution at its own temperature. For a neutral field they
therefore carry over to any static region bounded by two Killing horizons
quantized in this way, such as the region between the outer black-hole and
cosmological horizons of Reissner--Nordstr\"om--de~Sitter spacetime; for a
charged field, $\omega$ is replaced at each horizon by $\omega-q\Phi$, with
$\Phi$ the electrostatic potential of that horizon.
\appendix
\section{Reduced density matrices}
\label{app:states}

With the local bases of Sec.~\ref{sec:modes}, labelled $1,2,3$ in the order
given there, $\ket{ij}=\ket i_X\ket j_Y$, $P_{ij}\equiv\proj{ij}$ and
$b\equiv\sqrt{1-a^2}$, the four reduced states of the initial
state~\eqref{eq:initial} are
\begin{align}
\rho_{AB}&=W_{AB}\proj{\psi_{AB}}+W_{A\Bb}\,(a^2P_{13}+b^2P_{23})\nonumber\\
&\quad+W_{\Ab B}\,(b^2P_{31}+a^2P_{32})+W_{\Ab\Bb}\,P_{33},\\
\rho_{A\Bb}&=W_{AB}\,(a^2P_{11}+b^2P_{21})+W_{A\Bb}\proj{\psi_{A\Bb}}\nonumber\\
&\quad+W_{\Ab B}\,P_{31}+W_{\Ab\Bb}\,(a^2P_{33}+b^2P_{32}),\\
\rho_{\Ab B}&=W_{AB}\,(a^2P_{12}+b^2P_{11})+W_{A\Bb}\,P_{13}\nonumber\\
&\quad+W_{\Ab B}\proj{\psi_{\Ab B}}+W_{\Ab\Bb}\,(a^2P_{23}+b^2P_{33}),\\
\rho_{\Ab\Bb}&=W_{AB}\,P_{11}+W_{A\Bb}\,(a^2P_{13}+b^2P_{12})\nonumber\\
&\quad+W_{\Ab B}\,(a^2P_{21}+b^2P_{31})+W_{\Ab\Bb}\proj{\psi_{\Ab\Bb}},
\end{align}
with the normalized coherent vectors
\begin{equation}
\begin{aligned}
\ket{\psi_{AB}}&=a\ket{12}+b\,e^{i\varphi}\ket{21}, &
\ket{\psi_{A\Bb}}&=a\ket{13}-b\,e^{i\varphi}\ket{22},\\
\ket{\psi_{\Ab B}}&=a\ket{22}-b\,e^{i\varphi}\ket{31}, &
\ket{\psi_{\Ab\Bb}}&=a\ket{23}+b\,e^{i\varphi}\ket{32}.
\end{aligned}
\end{equation}
Summing all matrix elements gives Eq.~\eqref{eq:GXY}. The partial transpose maps
the coherence of $\ket{\psi_{XY}}$ onto the pairs $(\ket{11},\ket{22})$,
$(\ket{12},\ket{23})$, $(\ket{21},\ket{32})$ and $(\ket{22},\ket{33})$,
respectively, none of which is populated; each reduced state therefore has a
single negative partial-transpose eigenvalue, $-ab\,W_{XY}$, which gives
$\N_{XY}=ab\,W_{XY}$. All four matrices were checked against an explicit
construction of the four-mode state.


\end{document}